# urgap - unified resource governance and data provenance

Christian Fufezan
*GSK - RDTech - Data Engineering*
*Faculty of Engineering Sciences - Heidelberg University*

Tristan Ranff
*GSK - RDTech - Data Engineering*
*Faculty of Engineering Sciences - Heidelberg University*

Valentin Petzold
*GSK - RDTech - Data Engineering*
*Faculty of Engineering Sciences - Heidelberg University*

Manuel Kösters
*Department of Science - University Bern*
*GSK - RDTech - Data Engineering*

Artyom Vlasov
*GSK - RDTech - Data Engineering*

Sebastian A. Leidel
*Department of Science*
*University Bern*

Stefan Schulze
*Gosnell School of Life Sciences*
*Rochester Institute of Technology*

***Abstract*—Data intensive research now depends on repeated processing of large file collections, yet current practice often duplicates effort and obscures lineage. We describe urgap, a cloud-native framework for file-based data engineering that makes identity and provenance intrinsic to every artifact. To achieve this, urgap relies on location-agnostic data identity captured by the urgap canonical file signature (ucfs) and “Provenance as Code” (PaC) architecture. Outputs carry their own history, enabling safe reuse and automatic skipping of redundant steps across projects and platforms. Furthermore, urgap enables standardized microservices and exposure of all encapsulated processes as RESTful endpoints and Model Context Protocol (MCP) servers, the executors of modern agentic AI approaches. This paper presents urgap as an open-source foundation for file-based data engineering that facilitates standardized data provenance, aligns with FAIR principles, and addresses the increasingly distributed nature of data generation and consumption in rapidly developing environments. It reduces operational costs and environmental impact while enhancing adaptability to emerging technologies and ensuring compatibility across cloud providers and orchestration platforms.**

Corresponding authors CF and TR. Authors CF, TR, VP, MK and AV were part GSK, RTech, RDDT, QE&L, Data Engineering, Data Streams and Operations, Meyerhofstrasse 1, 69117 Heidelberg, Germany. CF, TR and VP are also members of the Faculty of Engineering Sciences - Universität Heidelberg, Im Neuenheimer Feld 364, 69120 Heidelberg, Germany. MK and SL are part of the Faculty of Science - Universität Bern, Freiestrasse 3, 3012 Bern, Switzerland. SS is member of Gosnell School of Life Sciences, Rochester Institute of Technology, 85 Lomb Memorial Drive, Rochester, NY 14623, USA. Emails: cf : christian@fufezan.net, tr: tristan.t.ranff@gsk.com, VP: valentin.petzold@web.de, MK: manuel.koesters@dkfz-heidelberg.de, AV: christian.x.fufezan@gsk.com, SL: sebastian.leidel@unibe.ch, SS: stefan.schulze@rit.edu

This work was supported by a grant by the Swiss National Science Foundation [grant ID 219536 to SAL].

## I. Landscape and Requirements for File-Based Data Engineering

### A. Large-scale data processing

Over the past decade, data production across many fields has surged. System-wide biological assays (genomics, transcriptomics, proteomics, metabolomics), satellite observations of Earth and space, fine-grained industrial telemetry, and the expanding use of social media, internet of things and artificial intelligence all contribute to annual volumes that often reach the peta- to exabyte range [1], [2], [3], [4], [5], [6], [7], [8]. This growth carries proportional increases in compute time, energy use, and operating expense [9], [10]. As cloud bills shift from minor to major budget lines, universities and companies are under pressure to optimize data operations while addressing environmental impacts [11], [12].

High-content research intensifies these pressures. Omics datasets and similar resources are repeatedly reanalyzed across projects and contexts [13], [14], [15]. The same data may be run through different pipelines for domain science, machine-learning development, regulatory reporting, or business intelligence [16], [17]. Without coordinated optimization, these reruns compound and waste resources [18].

In response, the FAIR principles [19] and comprehensive provenance have become operational requirements rather than optional ideals. Standardized metadata and complete lineage enable “smart rerun” logic that detects when a computation would reproduce an existing result and safely skips or reuses work (see **Fig. 1**). Embedding provenance into processing frameworks and applying execution-time optimization preserves analytical flexibility while curbing costs at scale [20].

### B. Standardized Data I/O

Efficient data I/O makes or breaks a pipeline. As volumes keep climbing [21], reliability, consistency, and scalability in I/O are non-negotiable [22]. Standards can help with this by employing common formats and serialization [23], transfer protocols [24], and clear API specs [25]. Using Parquet for storage [26], REST or GraphQL for web exchange [27], and agent protocols like MCP [28] or A2A for agentic-AI exchange [29] reduces friction across platforms.

Secret management secures the credentials that are required to move data. Services such as Google Cloud Secret Manager [30] and Azure Key Vault [31] abstract storage and delivery of keys and tokens. Good practice means short-lived generation, least-privilege access, thorough audit logs, and environment-scoped permissions. Standardizing and automating this flow keeps security tight without slowing developers.

Metadata systems handle how context is created, ingested, exchanged, and retrieved. In distributed architectures, solid metadata is essential for transparency, efficient operations, and compliance [32]. Useful patterns include automated ingestion, treating metadata as infrastructure-as-code, and wiring context into developer tools and catalogs e.g., via Terraform [33] or Collibra [34]. Make metadata a first-class part of the architecture to improve discovery and governance.

Telemetry and observability rely on consistent collection and analysis of logs, metrics, traces, and events. In complex systems, that foundation enables performance monitoring and incident response [35]. As teams adopt DevOps [36], [37], [38] and SRE practices [39], [40], standardized telemetry becomes a baseline for resilient, transparent data pipelines and infrastructure [41].

Implementing these pieces across clouds and orchestrators often invites custom glue-and-lock-in [42]. The way out is standardization and abstraction. Platform-agnostic interfaces and open standards preserve portability, keep operations consistent through change, and protect hard-won operational knowledge. The result is freedom to choose technology for business impact, not just compatibility or migration cost [43].

## *C. Processing Frameworks and Infrastructure*

Tooling moves fast. New processing frameworks [44], [45], [46], [47], storage systems [48], [49], and orchestrators [50] are developed constantly. Hard-coding pipelines to a specific stack is shortsighted. It is better to design around capabilities and add a thin abstraction so components can be swapped without disturbing the flow [51]. This keeps data pipelines and the infrastructure up-to-date without complex rebuilds.

This pays off when evaluating novel processing methods. The ability to introduce a new processing node into an existing pipeline, replace outdated nodes, and keep the rest of the data workflow graph intact [52], [53] adds significant value with little overhead. With smart rerun logic, results from competing approaches can be compared on the same inputs without requiring parallel pipelines, or duplicated effort allowing for data-driven adoption decisions and a lower associated risk [54].

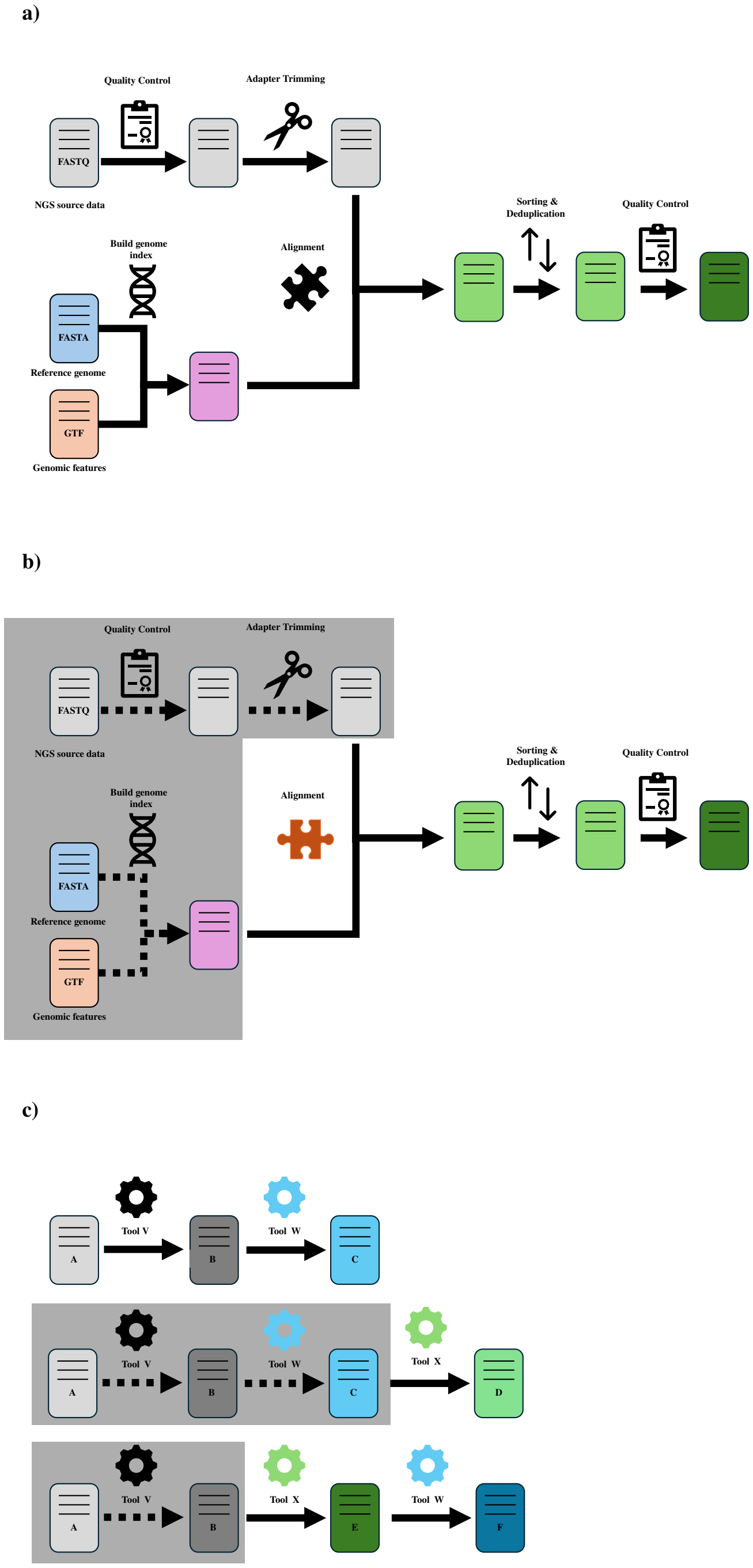

**Fig. 1. Examples of smart rerun logic.** **(a)** A typical NGS pipeline runs quality control and adapter trimming, indexes the reference genome, aligns reads, sorts and marks duplicates, then performs final QC. **(b)** When reprocessing with different alignment parameters, steps upstream of alignment (QC/trimming, indexing) are reused and skipped. Only alignment and downstream steps are rerun (grey indicates skipped). **(c)** Generalized cases across tools and pipelines: top: an initial run from Dataset A produces B (tool V) and C (tool W). Middle: extending the analysis to create D (tool X) runs only X, while V and W are skipped. Bottom: a forked pipeline still reuses V (skipped) but extends to X then W, so those two are executed to produce E and F.

Flexibility also smooths the development path to production environments. Engineers can prototype locally on representative samples, then run the same code unmodified in the cloud on full datasets [54], [55]. A good abstraction layer guarantees that parity. Smart deployment mechanisms can then efficiently provision only the necessary resources, whether for individual processing steps, complete pipelines, or supporting infrastructure [50]. This streamlining of development not only accelerates innovation cycles but also improves quality by enabling thorough testing under controlled conditions before production deployment, creating an agile data engineering practice that can respond rapidly to changing business requirements while maintaining operational excellence [56], [57].

### *D. Cloud-Native Design Principles*

Cloud-native data engineering gives teams the elasticity and resilience to handle spiky workloads while keeping costs in check [58], [59]. As more decisions hinge on real-time or near-real-time signals [58], scaling up or down without interruption is a business requirement, not a luxury.

The fragmentation of the modern data ecosystem further necessitates cloud-native approaches. Today’s data engineering teams must integrate with dozens of specialized tools and services often spanning multiple cloud providers and on-premises environments [60], [61], [62]. Cloud-native architectures, with their emphasis on containerization and microservices, allow organizations to create consistent data workflows that function identically regardless of where deployed. This infrastructure agnosticism is becoming increasingly valuable as regulatory requirements around data sovereignty and privacy compel organizations to maintain flexible deployment options across geographical boundaries and technological environments [63], [64].

Technology changes fast, and cloud-native design allows for the adoption of new frameworks without tearing up what is already working, offering competitive advantages to early adopters [65]. Decoupled services can be upgraded or swapped incrementally, lowering risk and cost [66]. As AI/ML moves to the center of data workflows, those services can expose resources via Model Context Protocol (MCP) servers as tools to agents and, by extension, to large language models [28].

Organizations investing in cloud-native data engineering today are not just solving current challenges but building the foundation for a future where data processing becomes increasingly decentralized, automated, and embedded throughout the business value chain.

## II. The `urgap` Framework

Here we present urgap, a comprehensive framework that we have developed to address the challenges in the modern file-based data engineering landscape. Urgap standardizes data identifiers, data and secret I/O handling, smart rerun logic, data lineage and provenance. It supports any stack and favors cloud-native patterns. The payoff is consistent operations across diverse environments and faster evaluation and adoption of new tech.

### *A. File Identity*

In file-centric pipelines, identity serves as the anchor and is indispensable in cloud-native systems. To make it simple and portable, we introduce the `urgap.UFile` and its associated urgap canonical file signature (`ucfs`), inspired by ISBNs for books. Just as the same title can live in many bookstores yet keep one identifier, `ucfs` lets identical data objects exist across storage backends and clouds while preserving identity. A ucfs combines the object name and a content hash, e.g. <object_name>@<md5>.

`urgap.UFile` uses standard URIs [67], [68] and assigns the object name to the fragment:

```
<schema>://<location>#<object_name>
```

The checksum is provided as a URI query parameter or as metadata tags. The hash algorithms are pluggable, e.g., MD5 or blake2. By separating where an object lives from what it is, `urgap` makes file identity location-agnostic enabling seamless retrieval and equality checks across clouds, simplifies migration, and lays the groundwork for a data cataloging, file mesh and discovery layer that exceeds traditional storage boundaries.

### *B. Data Provenance as Code*

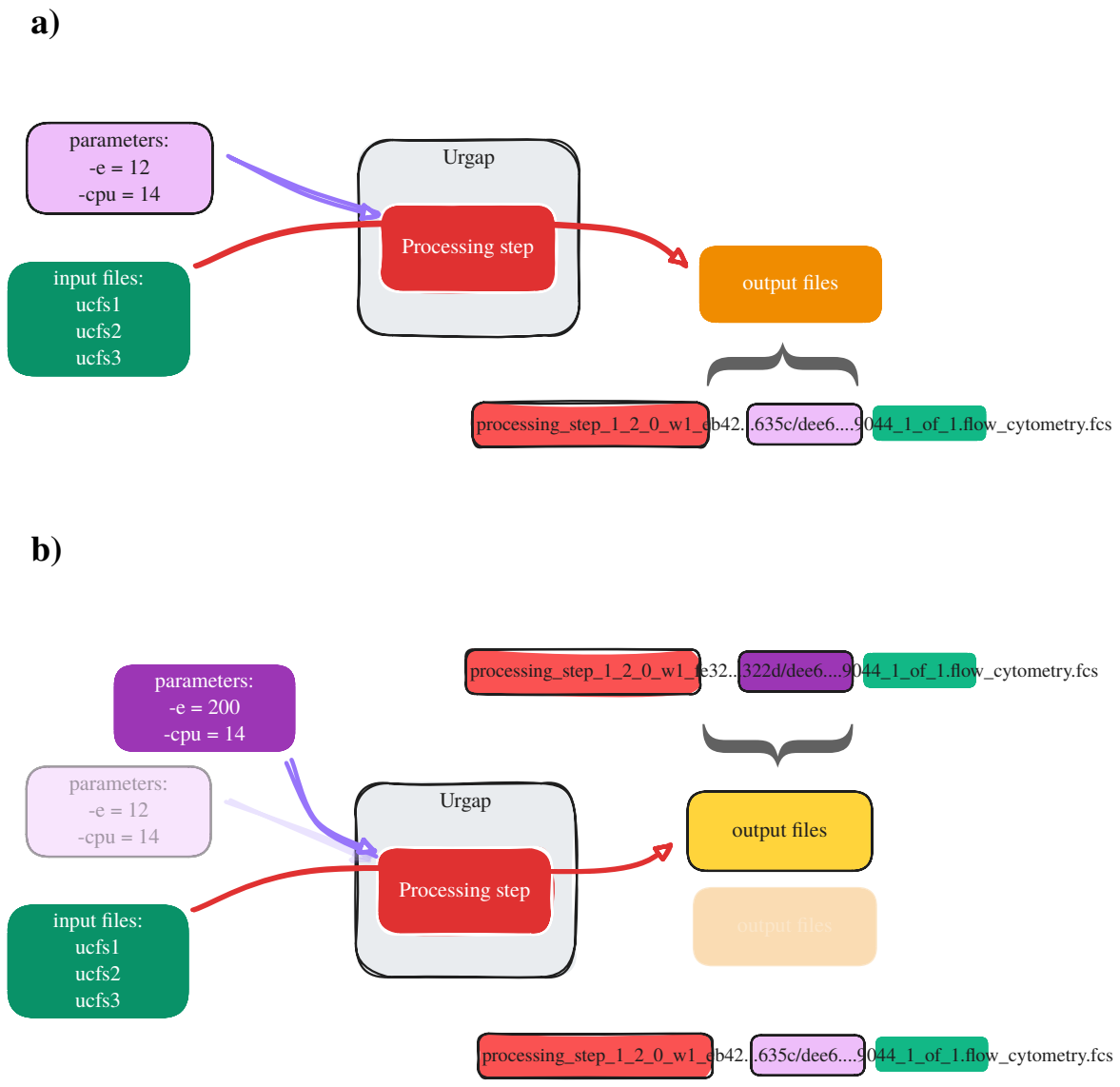

**Fig. 2. Provenance as Code (PaC). a)** Three elements feed the PaC hash for an output: i) the input files’ urgap canonical file signatures (ucfs, green), ii) the resource identifier (red), and iii) only those parameters that affect results (e.g., not thread counts, purple). **b)** Changing a result-affecting parameter yields a different parameter digest and thus a different PaC hash.

Provenance, lineage, and reproducibility sit at the core of modern workflows. We adopt Provenance as Code (PaC), a paradigm where lineage is embedded directly in the processing architecture rather than bolted on afterward.

Unlike traditional systems that record provenance through separate system stores [69], [70], [71], PaC encodes key lineage into the output filename. In urgap, users and pipelines do not choose output names. Each name is a deterministic digest of the processing parameters that affect results, the algorithm and its version, and the input file signatures (the list of ucfs, see below and **Fig. 2**). The result is an immutable PaC hash that supports global smart rerun and reproducibility. Files in different locations are treated as the same asset if their ucfs match, enabling identity-based reuse across environments.

The deterministic nature of PaC hashes extends naturally into the publication workflow. By embedding a PaC hash in a figure caption or supplementary material, authors create an auditable, citable link between a specific plot and the exact inputs, parameters, and algorithm versions that produced it. This anchors published results to a verifiable computational state, reinforcing FAIR principles and enabling independent replication or downstream reuse by the wider community.

Furthermore, the PaC design plays well with explicit pipeline specs, reproducible forks, and a data-mesh style where files are referenced by signature and resolved to physical locations through a decentralized, optionally customizable resolver.

Forking from an existing pipeline or defining one without knowing what outputs already exist, urgap will skip steps whose outputs are already present. The encoded provenance inherently supports the FAIR principles (Findable, Accessible, Interoperable, Reusable), as every asset carries its own lineage, making it self-describing and easier to govern without extra workload. Additionally, urgap tracks the lineage tree in ufile tags.

Since the PaC hash cannot directly be mapped back to execution details, additional run metadata has to be recorded elsewhere if required. Such a metadata storage capability is also implemented in urgap as `urgap.umeta` and is populated automatically during and after execution, tracking e.g. execution times and user-defined metrics. For end-to-end visibility, urgap also exports traces using the OpenTelemetry standard.

### *C. Standardized Service Interfaces*

Standardized interfaces create an abstraction layer that shields applications from the underlying implementation details, enabling seamless switching between providers and technologies as needs evolve. Without standardization, teams burn time writing bespoke connectors and maintaining integration glue code [72]. Clear, shared interfaces cut technical debt and free engineers to ship actual value instead of rebuilding the same integrations [73].

By separating the interface from its implementation, we have created a system where adding new back-ends for storage, secrets, metadata, and telemetry requires only implementing the standardized contract without modifying existing application code and those back-ends can then be addressed using standard URIs. The result is a platform that stays maintainable and adaptable as requirements and technologies change, without large-scale rewrites.

### *D. Portability Across Providers and Orchestrators*

The `urgap.unode` class is the heart of our processing abstraction. It turns standalone tools into standardized nodes and those into containerized microservices. By encapsulating tools with an urgap unode, developers can rely on robust and established data I/O, secret handling, metadata plumbing and thus they can focus on the data engineering logic. Since development starts with a containerized tool, a lightweight `urgap.unode` wrapper in addition to the urgap runtime converts any container with a tool into a standardized microservice that can be used in the same standardized way as all tools and across ecosystems. The result is a set of encapsulated units with consistent interfaces, easy to deploy, orchestrate, and monitor in any environment.

Standardizing common pipeline patterns then makes workflow authoring straightforward. To construct a pipeline nodes are wired together with urgap URIs that flow from one step to the next.

For example, a minimal pure-Python sketch:

```python
1  import urgap
2
3  ufiles = ["azure://dso.gsk.com/demo#data.csv"]
4  urun_dict = urgap.URunDict(
5      parameters={
6          "FilterTabularToCSV:1.0.0": {
7              "-q": "`spectrum_id` > 3000",
8          },
9      },
10     unode_parameters={
11         "remote_url": "http://t2.eastus2.azmk8s.io",
12     },
13 )
14
15 ft_node = urgap.init_unode("FilterTabularToCSV:1.0.0")
16 fltrd_csv = ft_node.run(urun_dict=urun_dict, ufiles=ufiles)
17 # unode.run returns list of URIs
18 ct_node = urgap.init_unode("CompressToTar:1.0.0")
19 result_tar = ct_node.run(urun_dict=urun_dict, ufiles=fltrd_csv)
```

Workflow description

The process begins by initializing a list of ufiles with a URI string (line 1).

A URunDict is then created (lines 2-13) containing two main configuration sections:

- Tool parameters (lines 5-9) - includes the remote_url parameter that specifies where the processing tool can be accessed
- General unode configuration (lines 10-12)

The workflow proceeds through two processing stages:

1) Filter Stage (lines 15-17)
   - The FilterTabularToCSV:1.0.0 unode is initialized
   - It runs with the input files and urun dict as parameters
   - Returns a new list of URIs

2) Compression Stage (lines 18-19)
   - The CompressToTar:1.0.0 unode is initialized
   - The filtered URIs from the previous stage are passed in as input
   - Produces the final compressed output

## III. Applications and Case Studies

### *A. Optimized Reanalysis of ‘Omics Datasets*

The Archaeal Proteome Project (ArcPP) is focused on the reanalysis of publicly available proteomics datasets for archaea [74]. It spans 8 species, dozens of datasets, and approximately 10 TB of data. Even on the medium scale of this project, the benefits of urgap have been significant and can be transferred to much larger projects such as the Human Proteome Project [75], MassIVE [76] or the PeptideAtlas [77].

Within the ArcPP, datasets are regularly reprocessed, e.g. to perform searches against a new version of a species’ reference proteome or ribosome profiling data, or to identify and quantify post-translational modifications (PTMs) [74], [78], [79]. With existing tools, these tasks would require extensive manual labor (e.g. re-executing workflows in GUI-based tools), data duplication (creating new folders for each new analysis to avoid overwriting or confusion of results), and duplication of processing steps (converting initial raw files to mzML and mgf files again). Due to urgap's programmatic interface and unique `ucfs`, reanalyses can be performed with a change of a single line of code/parameter, avoiding any data duplication, and automatically detecting and executing only steps that have not been previously run. The consistent execution of complete workflows, from raw files to final results, across all datasets, also ensures the comparability of results between datasets, avoiding scenarios where different datasets were processed with different versions of the reference proteome, or different PTMs. This way, new datasets can be seamlessly integrated into existing workflows, only requiring the addition of dataset-specific parameters, for which the field is currently adapting standardized metadata file formats [80]. Similarly, urgap facilitates the straightforward integration of new search or quantification engines into existing workflows. Once an engine is implemented in urgap (see below), using it for data reanalyses again requires only the change of a single line of code.

## *B. Streamlining Workflow Design*

Patient cohort analysis enables clinicians and researchers to identify population patterns, develop targeted interventions, understand disease mechanisms, and advance personalized medicine [81], [82]. However, initiatives like the European ‘1+ Million Genomes’ [83] now routinely involve datasets spanning hundreds of thousands of patients, creating substantial computational demands [84], [85], [86], [87].

Current biomedical research suffers from siloed data processing across research groups [88], [89]. Multiple laboratories analyze overlapping patient subsets using similar methods with minimal coordination. This fragmentation causes extensive redundancy-identical computationally intensive operations like reference genome indexing, sequence alignment, and variant calling are repeatedly performed. The duplication wastes computational resources, increases environmental impact through unnecessary energy consumption, and extends research timelines. It also reduces comparability between results due to workflow differences.

Urgap addresses these challenges through ucfs’ and Provenance as Code (PaC), which transforms how intermediate research outputs are identified and reused. By embedding data lineage into file signatures through ucfs definitions, urgap automatically detects previously computed results regardless of origin. Each analysis contributes to a growing pool of reusable intermediate outputs that can be shared between groups. For genomic workflows, resource-intensive operations like alignment and variant calling need only be performed once per sample, with results becoming instantly available to all researchers using urgap in their preferred orchestration tools and scaling platforms.

This approach accelerates discovery by reducing prototyping timelines and promotes FAIR principles [19]. Urgap's smart rerun logic and standardized interfaces enable seamless experimentation when researchers substitute pipeline components without redundant computation. The framework scales efficiently with growing cohort complexity while reducing environmental impact through systematic reuse of analytical products.

## *C. Migration Across Technology Platforms*

Migration or evaluation of novel tech stacks is particularly valuable in scientific research where processing techniques evolve rapidly and experimental validation across multiple methods is essential for scientific rigor [90]. Beyond technological agility, urgap's cloud provider-agnosticism addresses the complex regulatory landscape governing sensitive biomedical data. Research consortia frequently operate across jurisdictional boundaries with divergent data protection frameworks, such as GDPR [91] in Europe versus HIPAA [92] in the United States, requiring the flexibility to migrate workloads between cloud environments based on legal requirements rather than technical constraints. By decoupling processing logic from infrastructure dependencies, urgap enables organizations to maintain consistent operations while adapting deployment strategies to satisfy region-specific regulations. This capability extends to data source integration as well, allowing researchers to combine information from heterogeneous archives and clinical systems, a fundamental requirement for translational research that bridges basic science and clinical applications. As research increasingly requires integration of diverse data types across organizational boundaries, urgap's standardized interfaces and provenance tracking create a foundation where analyses can move seamlessly between environments while maintaining regulatory compliance and scientific reproducibility, ultimately accelerating discovery by removing technological barriers to collaboration.

## *D. Integration with Agentic AI*

In light of the recent surge in interest surrounding agentic AI [93], [94], we evaluated the readiness of our urgap processing nodes for this new paradigm. The prominent method for exposing tools to agentic AI is through Model Context Protocol (MCP) servers, first introduced by Anthropic [28]. An MCP server provides tools, resources, and prompts that integrate into a Large Language Model's (LLM) reasoning process. When a user makes a query, the system first retrieves the available tools and their usage instructions from the MCP server, injecting this information into the LLM's system prompt. This allows the LLM's proposed plan to invoke MCP tools and incorporate their results into its reasoning.

Because urgap's encapsulated tools are already exposed as micro-services, adapting them into MCP servers required minimal effort. This capability is now an integral part of urgap, enabling powerful, multi-agent setups. Like in the cases of exchanging the orchestration layer, the new system, here the LLM invoked by an agent using the MCP server, did not require any explanation on how to retrieve secrets or interact with the data. The complete process could be reduced to passing URI strings and parameters as json files. As a result, a user can now construct a data pipeline with a single prompt, such as: “*Filter CSV files from a specific GCP bucket using a pandas query and upload the results to an Azure blob*” or “*In my GCP project X and bucket Y I have a series of proteomics DDA samples in raw format, please convert those into mzml using parameter x: y and run MSFragger 3.0 as quick search against it. Show me the top 10 Proteins found*”. This case study demonstrates again how urgap’s architecture facilitates the rapid evaluation and integration of novel technologies.

## IV. Extending urgap

### A. Rapid Tool Integration

Frameworks live or die by low adoption friction. In `urgap`, that’s the role of the `unode`, a thin layer that bridges a resource and the framework. A `unode` adapts inputs, outputs and assembles the tool’s command line, removing the need to write glue code. To add a new tool to the `urgap` framework only the installation of `urgap` into an existing container and exposing it as an urgap microservice by setting the entrypoint to `uctl upi_serve --nodes NewTool:latest` is required.

## V. Future Directions

A centralized registry of object `ucfs` can underpin a discovery mesh, removing the need to know where data lives. Integrity and lineage remain verifiable while the system automatically picks an appropriate storage location. If a UFile is created without a location, the runtime treats it as a query to the mesh and resolves the optimal backend without user input.

## VI. Conclusions

Urgap delivers true cloud-provider-agnosticism without giving up performance. By packaging processing as containerized microservices and applying Provenance as Code (PaC), the underlying cloud and orchestrator become interchangeable and data becomes auditable. Whether deployed on AWS, Azure, Google Cloud, or a private cluster and whether orchestrated with Dataflow, Nextflow, Airflow, or others the same units behave the same way. Data I/O is handled by `urgap.UFile` objects identified by their `ucfs` rather than platform paths, while secrets and metadata are accessed through provider-neutral interfaces. This design avoids provider lock-in and keeps speed since urgap adapts access patterns to the deployment while preserving a consistent developer experience.

The microservice design opens up flexible scaling and scheduling. Nodes can be driven by Kubernetes, Apache Airflow, AWS Step Functions, Prefect, or any container-capable scheduler, and due to the use of PaC, produce identical outputs across environments and anchors data to a verifiable processing step.

Horizontal scale becomes trivial as each step is stateless and independently deployable, communicating via well-defined URIs that initialize `urgap.UFile` objects. That also enables burst strategies where users can scale to cloud for peak demands, while keeping steady states on private infrastructure. By cleanly separating processing logic from scaling and orchestration, urgap provides a future-proof foundation that can evolve with new infrastructure without redesigning pipelines.

### A. Acknowledgements

We would like to thank all urgap and ursgal contributors. This manuscript was written with the assistance of claude.ai, typst and ChatGPT.

### B. Resources

Source code: https://github.com/urgap/urgap
pypi: https://pypi.org/project/urgap/
slack: https://urgap.slack.com
documentation: https://urgap.github.io/urgap/